\documentclass[12pt,singlecolumn,notitlepage,amsmath,amssymb,aps,pre]{revtex4-2}
\usepackage{graphicx} 
\usepackage{amssymb}
\usepackage{amsmath}
\usepackage{subcaption}
\usepackage{hyperref}
\usepackage{lineno} 
\usepackage{color}
\usepackage[percent]{overpic}
\usepackage[T1]{fontenc}
\usepackage{tikz}
\usetikzlibrary{arrows.meta,positioning,calc,decorations.pathreplacing}

\hypersetup{colorlinks=true,linkcolor=blue,citecolor=blue,urlcolor=blue}
\begin{document}

\title{Multibranch Multifractal Spectra in Heterogeneous Time Series: A Cumulant-Based Analysis}

\author{Vivek Vaghela}
\author{Mukesh Tiwari}
\affiliation{Complex Systems Group, Dhirubhai Ambani University (Formerly DA-IICT), Gandhinagar, Gujarat, 382007, India}

\date{\today}

\begin{abstract}
The multifractal spectrum obtained from the Legendre transform in the measure-based formalism is concave and single-branched. In multifractal detrended fluctuation analysis (MFDFA), however, the spectrum can fold back on itself and become multibranched, since the generalized Hurst exponent is estimated over a finite range of scales. We examine how this behavior arises from changes in the distribution of local fluctuations with scale, using the cumulants of their logarithm. The scale dependence of the first few cumulants can account for turning points near the maximum of the spectrum. For a binomial cascade and a homogeneous self-affine time series, the cumulants vary linearly with the logarithm of scale, and the spectra are single-branched. In contrast, for a heterogeneous time series containing regions with different Hurst exponents, the cumulants vary nonlinearly with the logarithm of the scale. In addition, the spectrum becomes multibranched. Multibranch spectra are also observed in one-minute returns of the Nifty Bank index for windows containing periods of enhanced volatility. The corresponding low-order cumulant approximation reasonably reproduces the folded portions of these spectra.
\end{abstract}
\maketitle
\section{Introduction}

Complex systems, from turbulent flows and the human heart to financial markets and climate, are often studied through their time series~\cite{frisch1995,Ivanov1999,mantegna1999,KoscielnyBunde1998}. These time series typically exhibit fluctuations across many time scales, with periods of relatively weak activity interspersed with much larger variations (intermittency), and with correlations that may persist over long times~\cite{mandelbrot1963,Peng1993,Cont2001}. The organization of these fluctuations across time scales can contain information about the underlying dynamics that is not captured by statistical measures such as the mean and variance alone~\cite{Goldberger2002}. Studying the scaling properties of these fluctuations can reveal how their temporal organization changes from one period or regime to another, including changes associated with crises~\cite{sornette2003,Grech2004,Kiyono2006}.

Multifractal analysis, originally developed in the context of intermittency in fully developed turbulence~\cite{mandelbrot1974,ParisiFrisch1985}, provides a framework for describing such scaling through a spectrum of exponents~\cite{Halsey1986}. This spectrum is typically a concave curve, which can be determined from data~\cite{Chhabra1989} and whose width and shape characterize how small and large fluctuations scale. Estimating it from time series is, however, not straightforward, since time series often contain trends and other nonstationarities that can distort the estimated scaling~\cite{Hu2001,Chen2002}. Methods such as the wavelet transform modulus maxima method~\cite{Muzy1991} and multifractal detrended fluctuation analysis (MFDFA)~\cite{Kantelhardt2002} have been developed to address these challenges. MFDFA, in particular, has become one of the most widely used methods~\cite{Oswiecimka2006,Jiang2019}.

The observed features of the multifractal spectrum do not necessarily have a unique interpretation. For example, a large width may reflect temporal correlations, but it can also arise from broad fluctuation distributions, finite samples or isolated singularities~\cite{Drozdz2009,Zhou2012,oswiecimka2020}. In addition, multiple branches, where the spectrum folds back on itself, have also been observed in multifractal spectra. These are often regarded as spurious, arising from periodic trends, outliers, limited resolution of the data~\cite{Ludescher2011,Olivares2022,GomezGomez2022} or, in stock market indices, from periods containing crashes~\cite{Grech2016}. On the other hand, such features have also been interpreted as signatures of phase transitions~\cite{Klamut2020,Wong2022}, drawing on an analogy between multifractals and thermodynamics~\cite{Tel1988} that has also been applied to financial markets~\cite{Canessa2000,Bartolozzi2004,daFonseca2013}.

Distinguishing between these interpretations requires insight into how the features of the spectrum arise from the time series. Tests such as shuffling the time series, replacing its distribution with a Gaussian distribution, and comparing with finite-size thresholds separate the contributions of temporal correlations, the fluctuation distribution and the finite sample size to the observed multifractality~\cite{Kantelhardt2002,Zhou2012,GrechPamula2013}. However, these tests do not explain how multiple branches arise. Such branches can appear, for example, when there is a crossover, a change in the scaling behavior within the range of scales used to estimate the spectrum~\cite{Schumann2011}. Similarly, they can appear when periods with different fluctuation characteristics are included in the same analysis~\cite{Czarnecki2010}.

In this paper, we examine how combining regions with different fluctuation characteristics can produce multiple branches in MFDFA. Instead of the fluctuation function, we consider the distribution of the local fluctuations from which it is obtained, and study how the cumulants of the logarithm of these fluctuations change with scale. The rest of the paper is laid out as follows. In Sec.~\ref{sec:multibranch}, we describe MFDFA and the condition under which a multibranch spectrum arises. In Sec.~\ref{sec:cumulants}, we express the generalized Hurst exponent in terms of the scale dependence of the cumulants. In Sec.~\ref{sec:cases}, we apply this to a binomial cascade, a homogeneous self-affine time series and a heterogeneous time series containing regions with different Hurst exponents. In Sec.~\ref{sec:finance}, we analyze one-minute returns of the Nifty Bank index in three windows, containing an isolated extreme event, an extended period of enhanced volatility, and neither. Conclusions are presented in Sec.~\ref{sec:conclusions}. The steps of the derivations for the binomial cascade and for the heterogeneous time series are given in Appendices~\ref{app:bc_cumulants} and \ref{app:two_region1}, respectively.

\section{Multibranch spectra in MFDFA}
\label{sec:multibranch}
The multifractal formalism describes how an unevenly distributed measure changes with scale~\cite{Halsey1986,Feder1988}. Consider a unit mass distributed over a unit interval that is covered by boxes of size \(\epsilon\). The mass in the \(i\)th box is assumed to scale as  \(\mu_i(\epsilon)\sim\epsilon^{\alpha_i}\), where the singularity strength \(\alpha_i\) can vary from one box to another. The partition function defined as \(Z(q,\epsilon)=\sum_i\mu_i(\epsilon)^q\) combines the contributions of different boxes, with positive \(q\) emphasizing boxes with larger masses and negative \(q\) those with smaller masses. If the number of boxes with singularity strength near \(\alpha\) scales as \(\epsilon^{-f(\alpha)}\), then
\begin{equation}
Z(q,\epsilon)\sim\int\epsilon^{q\alpha-f(\alpha)}\,d\alpha ,
\label{eq:Zintegral}
\end{equation}
where \(f(\alpha)\) is the fractal dimension of the set of boxes with singularity strength \(\alpha\).
For small \(\epsilon\), the integral in Eq.~\eqref{eq:Zintegral} is dominated by the value of \(\alpha\) that minimizes \(q\alpha-f(\alpha)\), so that \(Z(q,\epsilon)\sim\epsilon^{\tau(q)}\), with \(\tau(q)=\min_{\alpha}[q\alpha-f(\alpha)]\). When the minimum is unique and \(\tau(q)\) is differentiable, the Legendre transform gives \(\alpha(q)=d\tau/dq\) and \(f(\alpha(q))=q\alpha(q)-\tau(q)\), where \(\alpha(q)\) is the singularity strength of the regions that dominate \(Z(q,\epsilon)\) at a given \(q\). Since \(\tau(q)\) is the minimum of functions that are linear in \(q\), \(d\alpha/dq=d^2\tau/dq^2\le0\), so that \(\alpha(q)\) cannot increase with \(q\), and the spectrum is single-branched.

In MFDFA, the mass in a box is replaced by the fluctuation in a window~\cite{Kantelhardt2002}. For a time series \(x_i\), \(i=1,\ldots,N\), we construct the profile \(Y(j)=\sum_{i=1}^{j}(x_i-\bar x)\). Starting from each end of the profile, we form \(N_s=\lfloor N/s\rfloor\) nonoverlapping windows of size \(s\), giving \(2N_s\) windows in total. For \(j=1,\ldots,s\), the profile in window \(\nu\) is
\[
Y_\nu(j)=
\begin{cases}
Y((\nu-1)s+j), & 1\leq\nu\leq N_s,\\
Y(N-(\nu-N_s)s+j), & N_s<\nu\leq 2N_s.
\end{cases}
\]
In each window, we fit and remove a polynomial trend \(y_\nu(j)\), taken to be linear in this paper. The local fluctuation is the root-mean-square of the residuals,
\begin{equation}\label{eq:Rnu}
R_\nu(s)=\big[\frac{1}{s}\sum_{j=1}^{s}\big(Y_\nu(j)-y_\nu(j)\big)^2\big]^{1/2}.
\end{equation}
At each scale, the local fluctuations form a distribution, and the fluctuation function is obtained from its \(q\)th moment
\begin{equation}
F_q(s)=\Big[\frac{1}{2N_s}\sum_{\nu=1}^{2N_s}R_\nu(s)^q\Big]^{1/q}.
\label{eq:Fq}
\end{equation}
As with the masses, positive \(q\) emphasizes windows with large fluctuations and negative \(q\) those with small fluctuations.

The scaling \(F_q(s)\sim s^{h(q)}\) is used to characterize the multifractal properties of the time series and the generalized Hurst exponent \(h(q)\) is obtained as the slope of \(\ln F_q\) against \(\ln s\). Since \(N_s\simeq N/s\), the sum over the windows, which plays the role of the partition function, scales as
\begin{equation}\label{eq:scalingRnu}
\sum_{\nu=1}^{2N_s}R_\nu(s)^q=2N_sF_q(s)^q\sim s^{qh(q)-1}.
\end{equation}
Comparing Eq.~\eqref{eq:scalingRnu} with \(Z(q,\epsilon)\sim\epsilon^{\tau(q)}\), where \(\epsilon=s/N\), gives \(\tau(q)=qh(q)-1\), and therefore
\begin{align}
\alpha(q)&=\frac{d\tau}{dq}=h(q)+qh'(q), \label{eq:alpha_hq}\\
f(\alpha(q))&=q\alpha(q)-\tau(q)=1+q^2h'(q). \label{eq:f_alpha_hq}
\end{align}
The shape of the spectrum is thus determined entirely by the \(q\) dependence of \(h(q)\). If \(d\alpha/dq=2h'(q)+qh''(q)\) vanishes and changes sign, \(\alpha(q)\) turns back, meaning the same value of \(\alpha(q)\) is reached at more than one \(q\), and the spectrum becomes multibranched. Such a reversal is excluded in the measure-based multifractal formalism, where \(\alpha(q) = \tau'(q)\) is nonincreasing because \(\tau(q)\) is concave. In MFDFA, however, \(\tau(q)\) is obtained from \(h(q)\) estimated over a finite range of scales, across which the windows that dominate the moments can change, so that no such constraint applies. Multibranch spectra are therefore usually analyzed through the form of \(h(q)\)~\cite{Klamut2020, Wong2022}. 

\begin{figure}[h]
    \centering

    \begin{minipage}[t]{0.48\textwidth}
        \centering
        \begin{overpic}[width=\linewidth]{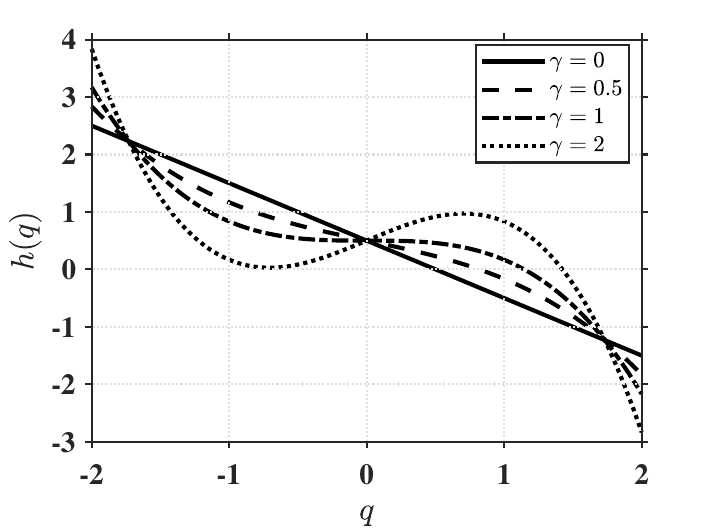}
            \put(-5,70){\textbf{(a)}}
        \end{overpic}
    \end{minipage}
    \hfill
    \begin{minipage}[t]{0.48\textwidth}
        \centering
        \begin{overpic}[width=\linewidth]{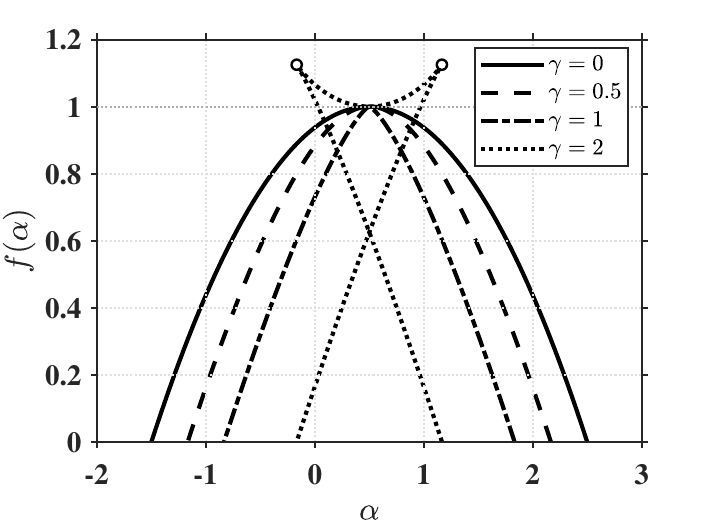}
            \put(-5,70){\textbf{(b)}}
        \end{overpic}
    \end{minipage}

  \caption{Effect of nonmonotonicity in (a) the generalized Hurst exponent \(h(q)\) on (b) the multifractal spectrum \(f(\alpha)\). The solid, dashed, dash-dotted and dotted curves correspond to \(\gamma=0\), \(0.5\), \(1\) and \(2\) in Eq.~\eqref{eq:h_lambda}, respectively. For \(\gamma=2\), \(h(q)\) is nonmonotonic and the spectrum develops multiple branches. The open circles mark the points where \(d\alpha/dq=0\). Between these points, the same value of \(\alpha\) can correspond to more than one value of \(q\).}
    \label{Fig:toy_legendre}
\end{figure}

Consider, for example, the phenomenological form 
\begin{equation}
h(q)=\frac{1}{2}-q+\gamma\left(q-\frac{q^3}{3}\right),
\label{eq:h_lambda}
\end{equation}
for which \(\tau(q)=q/2+(\gamma-1)q^2-\gamma q^4/3-1\), \(\alpha(q)=1/2+2(\gamma-1)q-4\gamma q^3/3\), and \(f(\alpha(q))=1+(\gamma-1)q^2-\gamma q^4\). For \(0\leq \gamma\leq 1\), both \(h(q)\) and \(\alpha(q)\) decrease monotonically with \(q\), and the spectrum is single-branched. At \(\gamma=1\), their derivatives vanish at \(q=0\), but do not change sign (Fig.~\ref{Fig:toy_legendre}(a)). For \(\gamma>1\), \(h(q)\) becomes nonmonotonic, and \(\alpha(q)\) has turning points at \(q_{\pm}=\pm\sqrt{(\gamma-1)/(2\gamma)}\), where \(d\alpha/dq\) changes sign. The mapping between \(q\) and \(\alpha\) is then no longer one-to-one, and the spectrum folds as shown in Fig.~\ref{Fig:toy_legendre}(b). For \(\gamma = 2\), the turning points occur at \(q_{\pm}=\pm1/2\) and are marked by the open circles.

According to Eq.~\eqref{eq:f_alpha_hq}, if \(h(q)\) increases with \(q\) over an interval, then \(h'(q)>0\) and therefore \(f(\alpha)>1\) there for \(q\neq 0\), as for \(\gamma>1\) near \(q=0\) in Eq.~\eqref{eq:h_lambda}. Such values are inconsistent with the interpretation of \(f(\alpha)\) as the fractal dimension of a set with singularity strength \(\alpha\). A multibranch spectrum that arises from an \(h(q)\) increasing over some range of \(q\) is therefore always accompanied by such values. Nevertheless, multibranching can also occur when \(h(q)\) decreases monotonically. Consider \(h(q)=a-b\tanh(q)\), with \(b>0\). Since \(h'(q)=-b\,\mathrm{sech}^2(q)<0\), \(h(q)\) decreases monotonically and \(f(\alpha)\leq 1\) for all \(q\). However, \(d\alpha/dq=2b\,\mathrm{sech}^2(q)\left[q\tanh(q)-1\right]\), which changes sign when \(q\tanh(q)=1\) at \(q\approx\pm 1.20\). The spectrum thus becomes multibranched even though \(h(q)\) is monotonic. Within the thermodynamic analogy of the multifractal formalism, in which $q$ plays the role of an inverse temperature~\cite{Bershadskii1998}, this corresponds to a change of sign of the specific-heat analogue $C(q)=-q^2\,d\alpha/dq$~\cite{Klamut2020}.

\section{Cumulants of the local fluctuations}
\label{sec:cumulants}
Since \(F_q(s)^q\) in Eq.~\eqref{eq:Fq} is the average of \(R_\nu(s)^q\) over the windows at scale \(s\), we consider the distribution \(P_s(R)\) of the local fluctuations \(R_\nu(s)\) in Eq.~\eqref{eq:Rnu}. The \(q\)th moment of this distribution is
\begin{equation}
M(q,s)=\frac{1}{2N_s}\sum_{\nu=1}^{2N_s}R_\nu(s)^q\simeq\int R^q P_s(R) dR ,
\label{eq:Mqs}
\end{equation}
so that, by Eq.~\eqref{eq:Fq}, \(F_q(s)=M(q,s)^{1/q}\). The generalized Hurst exponent \(h(q)\), and with it \(\alpha(q)\), therefore depends only on how \(P_s(R)\) changes with \(s\). Since \(h(q)\) is obtained from \(\ln F_q(s) = q^{-1}\ln M(q,s)\), it is convenient to work with the logarithmic local fluctuation \(X=\ln R\), for which \(R^q=e^{qX}\). If \(\rho_s(X)\) denotes the distribution of \(X\) at scale \(s\), then
\begin{equation}\label{Eq:Mqs_int_form}
M(q,s)=\int e^{qX}\rho_s(X)\,dX
\end{equation}
is the moment-generating function of \(X\) at that scale. Expanding \(e^{qX}\) in powers of \(q\) gives \(M(q,s)=\sum_{n\ge0}\langle X^n\rangle_s\,q^n/n!\), where \(\langle X^n\rangle_s\) are the moments of \(X\) at scale \(s\) and \(\langle X^0\rangle_s=1\). Taking the logarithm and collecting powers of \(q\) gives
\begin{equation}\label{Eq:M_qs_cumulant_form}
\ln M(q,s)=\sum_{n=1}^{\infty}\frac{\kappa_n(s)}{n!}\,q^n ,
\end{equation}
where \(\kappa_n(s)\) are the cumulants of \(X\). Since \(F_q(s)=M(q,s)^{1/q}\),
\begin{equation}
\ln F_q(s)=\sum_{n=1}^{\infty}\frac{\kappa_n(s)}{n!}\,q^{n-1}.
\label{eq:Fq_cumulants}
\end{equation}
The scaling of the fluctuation function is therefore determined by how the cumulants change with scale. From Eq.~\eqref{eq:Fq_cumulants}, we can write 
\begin{equation}
h(q,s)=\frac{\partial \ln F_q(s)}{\partial \ln s} = \sum_{n=1}^{\infty}\frac{q^{n-1}}{n!}\,c_n(s)=c_1(s)+\frac{q}{2}\,c_2(s)+\frac{q^2}{6}\,c_3(s)+\cdots,
\label{eq:h_cumulants_c}
\end{equation}
which is the local scaling exponent at scale \(s\), with \(c_n(s)=\partial\kappa_n(s)/\partial\ln s\). The scale dependence of the first cumulant gives the \(q\)-independent part of \(h(q,s)\), and the second and higher cumulants give the \(q\)-dependent terms. If each cumulant varies linearly with \(\ln s\) over the fitted range, the slopes \(c_n\) are constants. In this case, \(h(q,s)\) does not depend on \(s\) and coincides with the generalized Hurst exponent \(h(q)\), and \(F_q(s)\sim s^{h(q)}\). Similar log-cumulant expansions have been used to study the scale dependence of velocity-increment magnitudes in turbulence~\cite{Delour2001} and wavelet leaders~\cite{WendtAbry2007}. Log-cumulants have also been estimated from MFDFA fluctuations and compared with those obtained from wavelet \(p\)-leaders~\cite{Leonarduzzi2016}. Here, we use the cumulant expansion to examine how multibranch spectra arise in MFDFA.

Defining the local singularity strength \(\alpha(q,s)=h(q,s)+q\,\partial h(q,s)/\partial q\), in analogy with Eq.~\eqref{eq:alpha_hq}, we obtain
\begin{equation}
\frac{\partial\alpha(q,s)}{\partial q}=c_2(s)+q\,c_3(s)+\frac{q^2}{2}\,c_4(s)+\cdots .
\label{eq:dalpha_cumulants}
\end{equation}
A turning point of \(\alpha(q,s)\) thus requires this series to change sign, which depends on how the variance and higher cumulants of \(\ln R\) change with scale. The form in Eq.~\eqref{eq:h_lambda}, for instance, corresponds to \(c_1=1/2\), \(c_2=2(\gamma-1)\), \(c_3=0\) and \(c_4=-8\gamma\), so that \(\partial\alpha/\partial q=2(\gamma-1)-4\gamma q^2\). 

\section{Cumulants of model time series}
\label{sec:cases}
We apply the cumulant formalism to three model time series. The first is the binomial cascade, whose multifractal spectrum is known analytically. A homogeneous self-affine time series with a single Hurst exponent provides the monofractal case. Finally, a heterogeneous time series containing regions with different Hurst exponents allows us to examine the effects of mixing different scaling behaviors.

\subsection{Binomial cascade}
\begin{figure}[!h]
\centering
    \includegraphics[width=1.0\columnwidth]{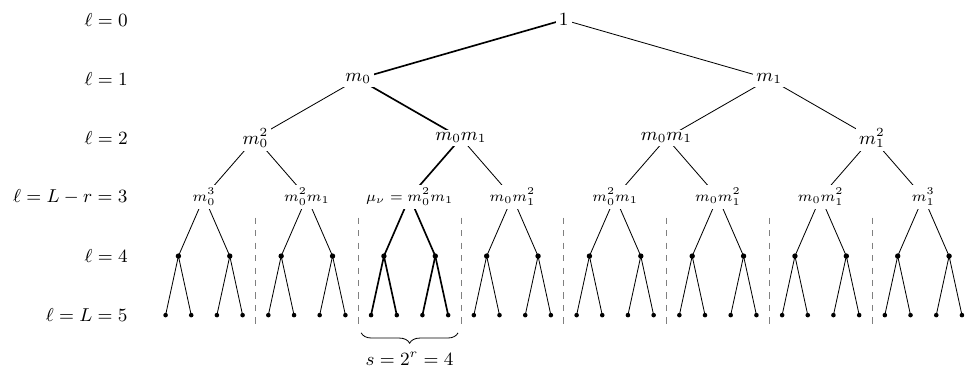}
\caption{Binomial cascade of depth \(L=5\), starting from unit mass. At
each branching, the left and right descendants receive fractions \(m_0\)
and \(m_1\) of the mass of their parent, so that a node at level \(\ell\)
reached through \(k\) left branchings has mass \(m_0^k m_1^{\ell-k}\).
The dashed lines divide the \(N=2^L\) terminal intervals into windows of
size \(s=2^r=4\), each consisting of the \(2^r\) descendants of one node
at level \(L-r\). The thick lines mark the \(L-r\) branches leading to
one such node, \(\mu_\nu=m_0^2m_1\), and the \(r\) branches within its
window.}
\label{fig:binomial_tree}
\end{figure}

The binomial cascade, shown in Fig.~\ref{fig:binomial_tree}, distributes a unit mass over the unit interval by repeated subdivision. At each level, every interval, represented by a node in the figure, is divided into two equal parts, with the left and right parts receiving fractions \(m_0\) and \(m_1=1-m_0\) of the parent mass~\cite{Halsey1986,Feder1988}. After \(L\) levels, each interval has length \(\epsilon = 2^{-L}\), and an interval reached through \(k\) left and \(L-k\) right branches has mass \(m_0^k m_1^{L-k}\). Since there are \(\binom{L}{k}\) such intervals, the partition function is \(Z(q,\epsilon)=\sum_{k=0}^{L}\binom{L}{k}\big(m_0^k m_1^{L-k}\big)^q=\left(m_0^q+m_1^q\right)^L\). The mass exponent, generalized Hurst exponent, singularity strength, and multifractal spectrum are
\begin{align}
\tau(q) &= -\log_2\!\left(m_0^q+m_1^q\right), \label{eq:bc_tau}\\
h(q) &= \frac{1-\log_2\!\left(m_0^q+m_1^q\right)}{q}, \label{eq:bc_h}\\
\alpha(q) &= -\left[w\log_2m_0+(1-w)\log_2m_1\right], \label{eq:bc_alpha}\\
f(\alpha(q)) &= -w\log_2w-(1-w)\log_2(1-w), \label{eq:bc_f}
\end{align}
respectively, where \(w(q)=m_0^q/(m_0^q+m_1^q)\). At \(q=0\), the limiting value is \(h(0) = -\log_2(m_0m_1)/2\).  

We construct a time series \(x_i, i=1,\ldots,N\), from the masses of the \(N = 2^L\) intervals, ordered from left to right. To connect this time series with MFDFA, we consider windows of size \(s=2^r\), with \(r<L\). As shown in Fig.~\ref{fig:binomial_tree}, each window contains the \(2^r\) descendants of a single node at level \(L-r\). If \(\mu_\nu\) denotes the mass of the node associated with the \(\nu\)th window, the path to any interval in this window consists of the \(L-r\) branches leading to \(\mu_\nu\), followed by \(r\) branches within this window. Every value in the window can therefore be written as \(x_{\nu,j}=\mu_\nu z_j^{(r)}\), \(j=1,\ldots,2^r\), where \(z_j^{(r)}\) are the masses of an \(r\)-level binomial cascade and are the same for every window. For example, for \(r=2\), the window below the node \(\mu_\nu=m_0^2m_1\) in Fig.~\ref{fig:binomial_tree} contains the values \(\mu_\nu m_0^2\), \(\mu_\nu m_0m_1\), \(\mu_\nu m_1m_0\), and \(\mu_\nu m_1^2\). Thus, \(z^{(2)}=(m_0^2,\,m_0m_1,\,m_1m_0,\,m_1^2)\), and every other window has this pattern multiplied by its own node mass. 

\begin{figure}[h]
    \centering

    \begin{minipage}[t]{0.48\textwidth}
        \centering
        \begin{overpic}[width=\linewidth]{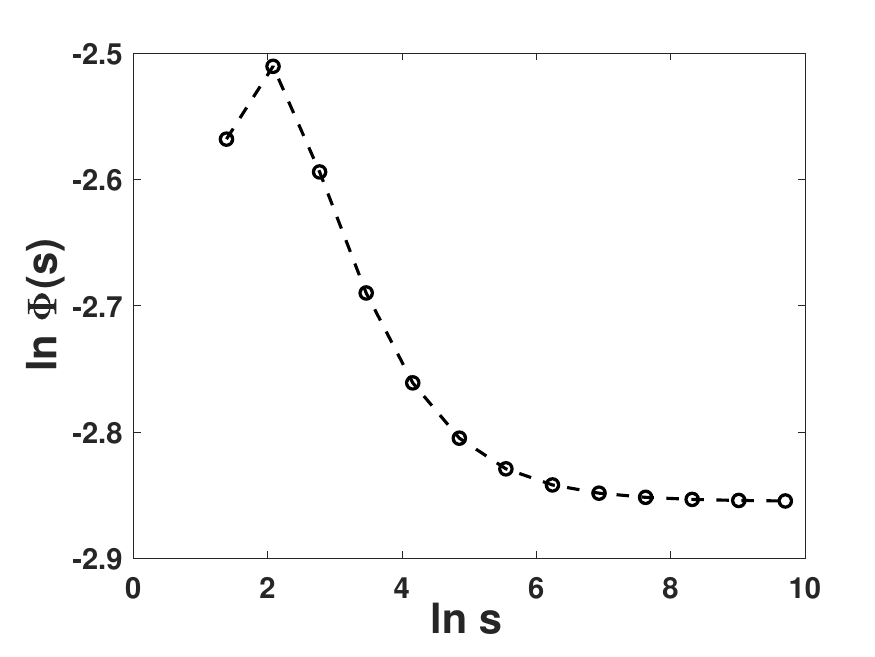}
            \put(-5,70){\textbf{(a)}}
        \end{overpic}
    \end{minipage}
    \hfill
    \begin{minipage}[t]{0.48\textwidth}
        \centering
        \begin{overpic}[width=\linewidth]{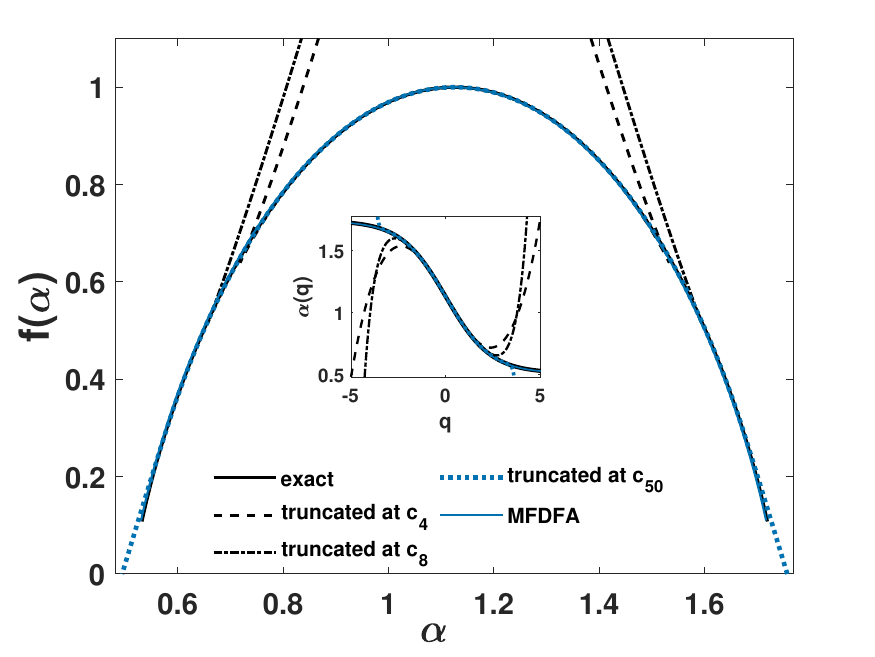}
            \put(-5,70){\textbf{(b)}}
        \end{overpic}
    \end{minipage}

  \caption{Binomial cascade with \(m_0=0.3\) and \(L=20\). (a) Logarithm of \(\Phi(s)\), the factor common to the local fluctuations of all windows at scale \(s\) [Eq.~\eqref{eq:bc_R}], against \(\ln s\). (b) Exact (solid black) and MFDFA (solid blue) multifractal spectra \(f(\alpha)\), with \(h(q)\) fitted over \(2^{10}\le s\le2^{14}\), and spectra obtained from the cumulant series truncated at \(c_4\) (dashed), \(c_8\) (dash-dotted) and \(c_{50}\) (dotted). The inset shows the corresponding \(\alpha(q)\) for \(-5\le q\le5\).}
\label{fig:binomial_results}
\end{figure}

For the \(\nu\)th window, the profile can be written as
\begin{equation*}
Y_\nu(j)=Y\big((\nu-1)s+j\big)=Y\big((\nu-1)s\big)-j\bar x+\mu_\nu\sum_{i=1}^{j}z_i^{(r)},
\end{equation*}
where \(j=1,\ldots,s\). The first term is the value of the profile at the end of the previous window and is constant within the window, while the second arises from the subtraction of the mean \(\bar x\) in the profile and is linear in \(j\). Linear detrending removes both, and what remains is \(\mu_\nu\) times the detrended cumulative sum of \(z^{(r)}\), which is the same in every window. The local fluctuation in Eq.~\eqref{eq:Rnu} is therefore
\begin{equation}
R_\nu(s)=\mu_\nu \Phi(s),
\label{eq:bc_R}
\end{equation}
where \(\Phi(s)\) is the root-mean-square of the detrended cumulative sum of \(z^{(r)}\) and, as shown in Fig.~\ref{fig:binomial_results}(a), approaches a constant as \(s\) increases. Since \(\binom{L-r}{k}\) of the \(2^{L-r}\) nodes have mass \(m_0^k m_1^{\,L-r-k}\), the distribution of the local fluctuations at scale \(s\) is
\begin{equation}
P_s(R)=\frac{1}{2^{\,L-r}}\sum_{k=0}^{L-r}\binom{L-r}{k}\,\delta\big(R-\Phi(s)\, m_0^k m_1^{\,L-r-k}\big),
\label{eq:bc_PR}
\end{equation}
where each delta function marks one of the discrete values of \(R_\nu(s)\), weighted by the fraction of windows taking it. For example, for \(L=5\) and \(s=4\) in Fig.~\ref{fig:binomial_tree}, the eight windows have fluctuations \(\Phi(4)\,m_0^3\), \(\Phi(4)\,m_0^2m_1\), \(\Phi(4)\,m_0m_1^2\) and \(\Phi(4)\,m_1^3\) with respective fractions \(1/8\), \(3/8\), \(3/8\) and \(1/8\).

Using Eq.~\eqref{eq:bc_PR} in Eq.~\eqref{eq:Mqs}, with \(L-r=L-\ln s/\ln2\), and expanding in powers of \(q\) (see Appendix~\ref{app:bc_cumulants} for details), the fluctuation function becomes
\begin{equation}
\ln F_q(s)=\ln\Phi(s)+\frac{1}{2}\left(L-\frac{\ln s}{\ln2}\right)\ln(m_0m_1)
+\left(L-\frac{\ln s}{\ln2}\right)\sum_{n=1}^{\infty}\frac{(2^{2n}-1)B_{2n}}{2n\,(2n)!}\,\eta^{2n}q^{2n-1},
\label{eq:bc_lnFq}
\end{equation}
where \(\eta=\ln(m_0/m_1)\) and \(B_{2n}\) are the Bernoulli numbers (\(B_2=1/6\), \(B_4=-1/30\), \(B_6=1/42,\ldots\)). Apart from \(\ln\Phi(s)\), every term in Eq.~\eqref{eq:bc_lnFq} is linear in \(\ln s\). If \(\Phi(s)\) does not depend on \(s\), the definition of \(h(q,s)\) in Eq.~\eqref{eq:h_cumulants_c} gives
\begin{equation}
h(q,s)=h(q)=-\frac{1}{2}\log_2(m_0m_1)-\frac{1}{\ln2}\sum_{n=1}^{\infty}\frac{(2^{2n}-1)B_{2n}}{2n\,(2n)!}\,\eta^{2n}q^{2n-1},
\label{eq:bc_hq_series}
\end{equation}
which is the expansion of Eq.~\eqref{eq:bc_h} in powers of \(q\). Comparing with Eq.~\eqref{eq:h_cumulants_c}, the cumulant slopes are \(c_1=-\tfrac12\log_2(m_0m_1)\), \(c_{2n+1}=0\) for \(n\ge1\), since the distribution of \(X\) is symmetric, and
\begin{equation}
c_{2n}=-\frac{(2^{2n}-1)B_{2n}}{2n\ln2}\,\eta^{2n}.
\label{eq:bc_cn}
\end{equation}
All slopes are constants. In particular, \(c_2=-\eta^2/(4\ln2)<0\), so the distribution of \(X\) narrows as the windows become larger, because each window then has fewer branches above it. Note that if \(\Phi(s)\) is not constant, it affects only \(\kappa_1 (s)\), adding a \(q\)-independent term \(d\ln\Phi(s)/d\ln s\) to \(h(q,s)\). 

In Fig.~\ref{fig:binomial_results}(b), we show the multifractal spectrum obtained from MFDFA, together with the exact result and the spectra obtained by truncating the series in Eq.~\eqref{eq:bc_hq_series}. The MFDFA estimate agrees with the exact spectrum, and both are single-branched, since \(\alpha(q)\) decreases monotonically with \(q\), as shown in the inset. The truncated series reproduce the exact spectrum 
near its peak, where \(|q|\) is small, but depart from it at larger \(|q|\). For the truncations at \(c_4\) and \(c_8\), \(\alpha(q)\) turns back, and the spectrum develops additional branches. Including more terms improves the agreement over a wider range near \(q=0\), although deviations can still occur at larger \(|q|\). These branches are produced by the truncation and do not reflect a property of the time series. In real time series, where higher-order cumulants may be difficult to estimate reliably, turning points obtained from a truncated series should therefore be checked for stability as further cumulants are included and compared with \(\alpha(q)\) obtained directly from MFDFA.

\subsection{Homogeneous self-affine time series}
\label{sec:homogeneous}
\begin{figure}[!h]
    \centering
    \includegraphics[width=0.7\columnwidth]{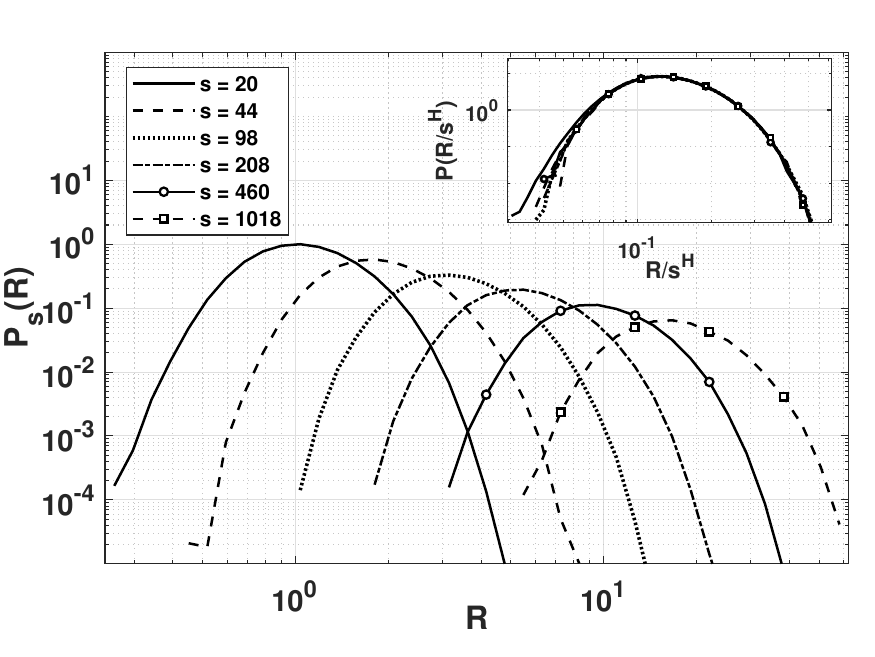}
  \caption{Distribution \(P_s(R)\) of the local fluctuations \(R\) at approximately logarithmically spaced scales for fractional Brownian motion of length \(N=2^{24}\) with \(H=0.7\), used as the profile. The inset shows the distribution of the rescaled fluctuations \(R/s^{H}\), which collapse onto a common curve \(P(R/s^{H})\).}
\label{fig:dist_collapse}
\end{figure}
For a homogeneous self-affine time series characterized by a single Hurst exponent \(H\), the distribution of the local fluctuations scales as \(P_s(R)=s^{-H}P(R/s^{H})\), where \(P\) is the scale-independent distribution of \(u=R/s^{H}\). This is shown in Fig.~\ref{fig:dist_collapse} for fractional Brownian motion (fBm) with \(H=0.7\), used directly as the profile in MFDFA. As \(s\) increases, the distributions shift toward larger fluctuations, but the rescaled distributions collapse onto a common curve, as shown in the inset. In terms of \(X=\ln R\), we obtain \(X=H\ln s+\ln u\), and the corresponding moment-generating function is
\begin{equation}
M(q,s)=\left\langle e^{qH\ln s+q\ln u}\right\rangle=s^{qH}\langle u^{q}\rangle .
\label{eq:hom_M}
\end{equation}
Taking the logarithm gives \(\ln M(q,s)=qH\ln s+\ln\langle u^q\rangle\), where the second term is the cumulant-generating function of \(\ln u\). Expanding it as \(\ln\langle u^q\rangle=\sum_{n=1}^{\infty}a_nq^n/n!\), where \(a_n\) are the cumulants of \(\ln u\), we obtain
\begin{equation}
\ln M(q,s)=q\left(H\ln s+a_1\right)+\sum_{n=2}^{\infty}\frac{a_n}{n!}\,q^n .
\label{eq:hom_lnM}
\end{equation}
Since the distribution of \(u\) is independent of \(s\), all \(a_n\) are constants. Comparing Eq.~\eqref{eq:hom_lnM} with Eq.~\eqref{Eq:M_qs_cumulant_form} gives \(\kappa_1(s)=H\ln s+a_1\) and \(\kappa_n (s)=a_n\) for \(n\ge2\). Only the first cumulant varies with scale, so that \(c_1=H\) and \(c_n=0\) for \(n\ge2\), and Eq.~\eqref{eq:h_cumulants_c} gives \(h(q,s)=H\) for all \(q\). Consequently, \(\alpha(q)=H\) and \(f(\alpha)=1\), and the spectrum reduces to the single point \((H,1)\).

\subsection{Heterogeneous time series}
\label{sec:heterogeneous}
\begin{figure}[!h]
    \centering
    \begin{overpic}[width=0.7\columnwidth]{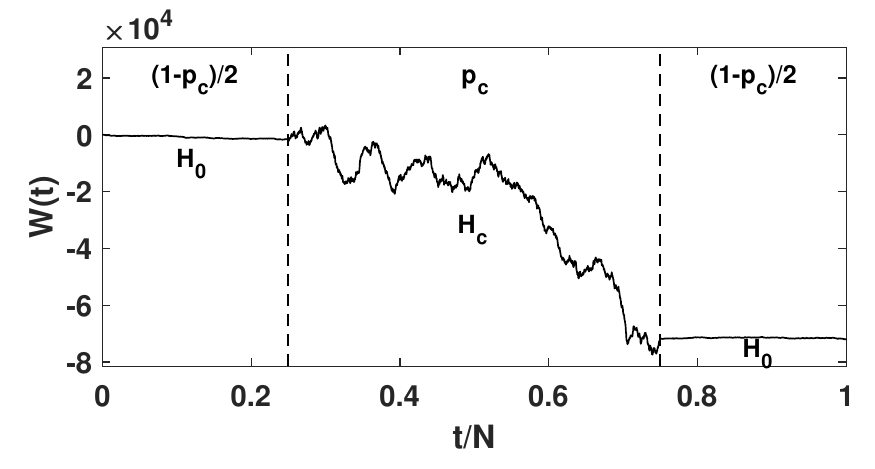}
        \put(1,50){(a)}
    \end{overpic}

    \vspace{2mm}

    \begin{overpic}[width=0.7\columnwidth]{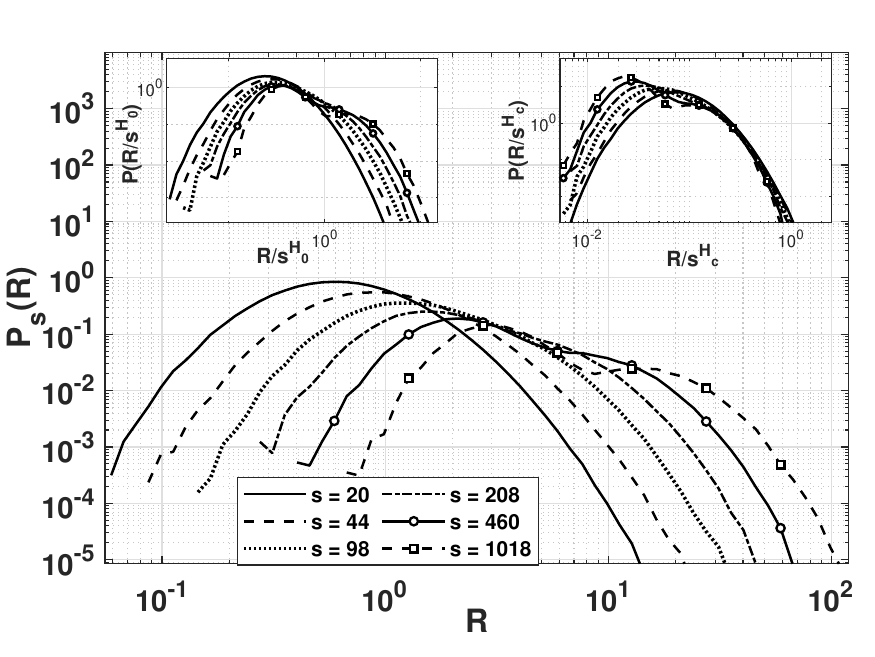}
        \put(1,71){(b)}
    \end{overpic}
   \caption{(a) A heterogeneous multifractal random walk \(W(t)\) of length \(N=2^{24}\) with \(H_0=0.3\), \(H_c=0.7\), \(\lambda_0^2=\lambda_c^2=0.05\) and \(p_c=0.5\). The vertical dashed lines mark the interfaces between the three regions. (b) Distribution \(P_s(R)\) of the local fluctuations \(R\) at different scales \(s\). The upper-left and upper-right insets in (b) show the distributions after rescaling \(R\) by \(s^{H_0}\) and \(s^{H_c}\), respectively.}
    \label{fig:sandwich_P}
\end{figure}

To examine how regions with different Hurst exponents affect the distribution of the local fluctuations, we consider a time series of length \(N=2^{24}\) consisting of a central region with Hurst exponent \(H_c=0.7\), occupying a fraction \(p_c=0.5\) of the series, placed between two outer regions with \(H_0=0.3\), as shown in Fig.~\ref{fig:sandwich_P}(a). The increments in each region are generated using a multifractal random walk~\cite{Bacry2001}, \(x(t)=\xi(t)e^{\omega(t)}\), where \(\xi(t)\) is fractional Gaussian noise with the Hurst exponent of that region and \(\omega(t)\) is a Gaussian log-volatility process with intermittency parameter \(\lambda^2=0.05\). In contrast to the homogeneous case, the distributions do not collapse when rescaled by either \(s^{H_0}\) or \(s^{H_c}\), as shown in Fig.~\ref{fig:sandwich_P}(b). Each rescaling brings together the fluctuations from one region but not those from the other. For the two homogeneous self-affine regions, neglecting windows crossing the interfaces, the local scaling exponent of the combined series can be written as 
\begin{equation}\label{eq:hetero_h}
h(q,s) = H_0 + p_c \Delta H \frac{e^{\Lambda(q,s)}}{1 +p_c(e^{\Lambda(q,s)} - 1)}
\end{equation}
where \(\Delta H = H_c -H_0\) and \(\Lambda(q,s) = \ln(M_c(q,s)/M_0(q,s))\), with \(M_c\) and \(M_0\) being the moment generating functions of the logarithmic local fluctuations in the central and outer regions, respectively. The detailed derivation is given in Appendix~\ref{app:two_region1}. The mixing thus introduces a dependence on both \(q\) and \(s\), even though each region has a fixed Hurst exponent. Eq.~\eqref{eq:hetero_h} provides an approximation to the weakly intermittent series considered in this paper. 

\begin{figure*}[!h]
    \centering

    \begin{minipage}[c]{0.62\textwidth}
        \centering
        \begin{overpic}[width=\linewidth]
            {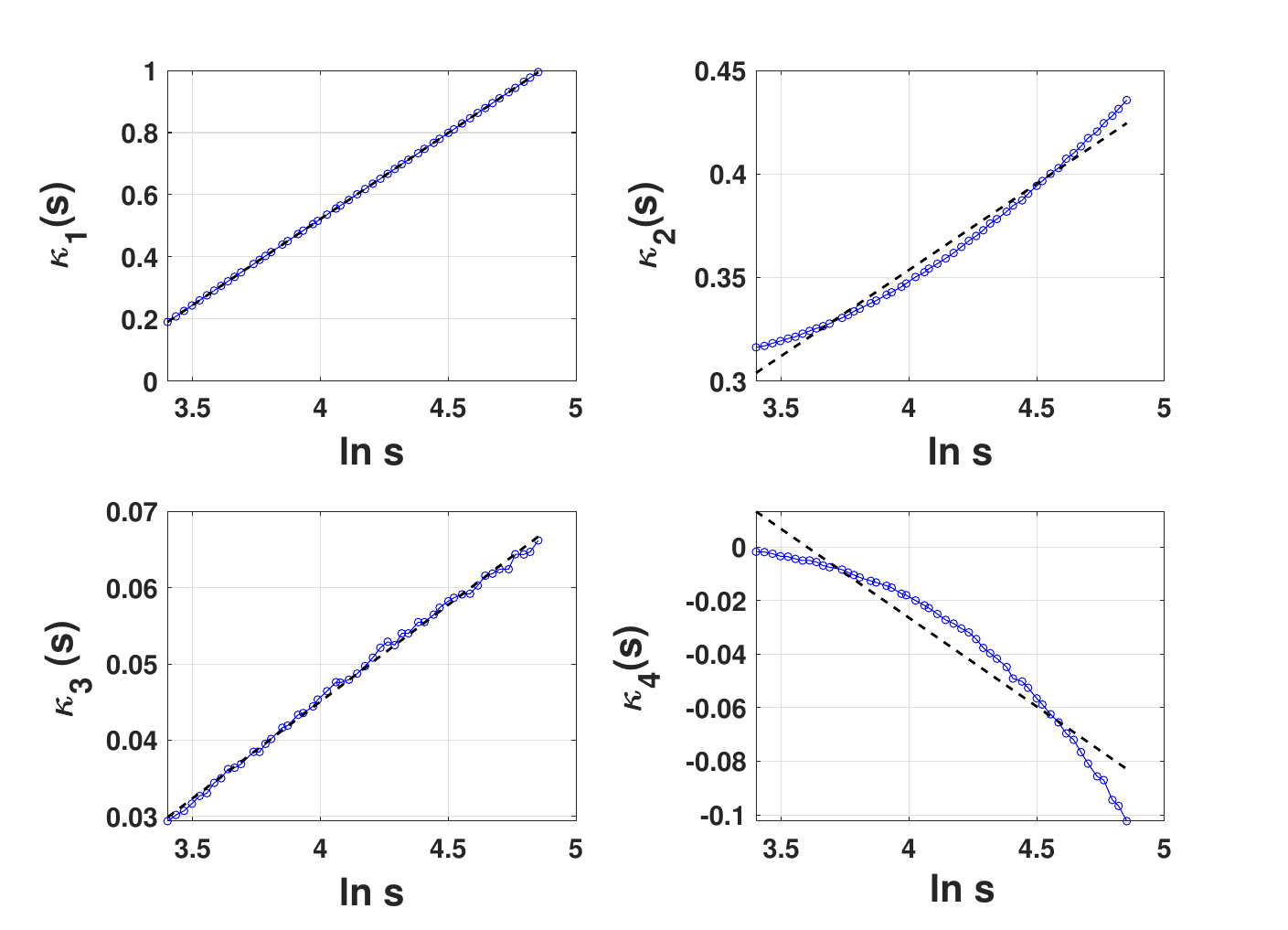}
            \put(2,70){\textbf{(a)}}
        \end{overpic}
    \end{minipage}
    \hfill
    \begin{minipage}[c]{0.34\textwidth}
        \centering

        \begin{overpic}[width=\linewidth,height=0.25\textheight,
                        keepaspectratio]
            {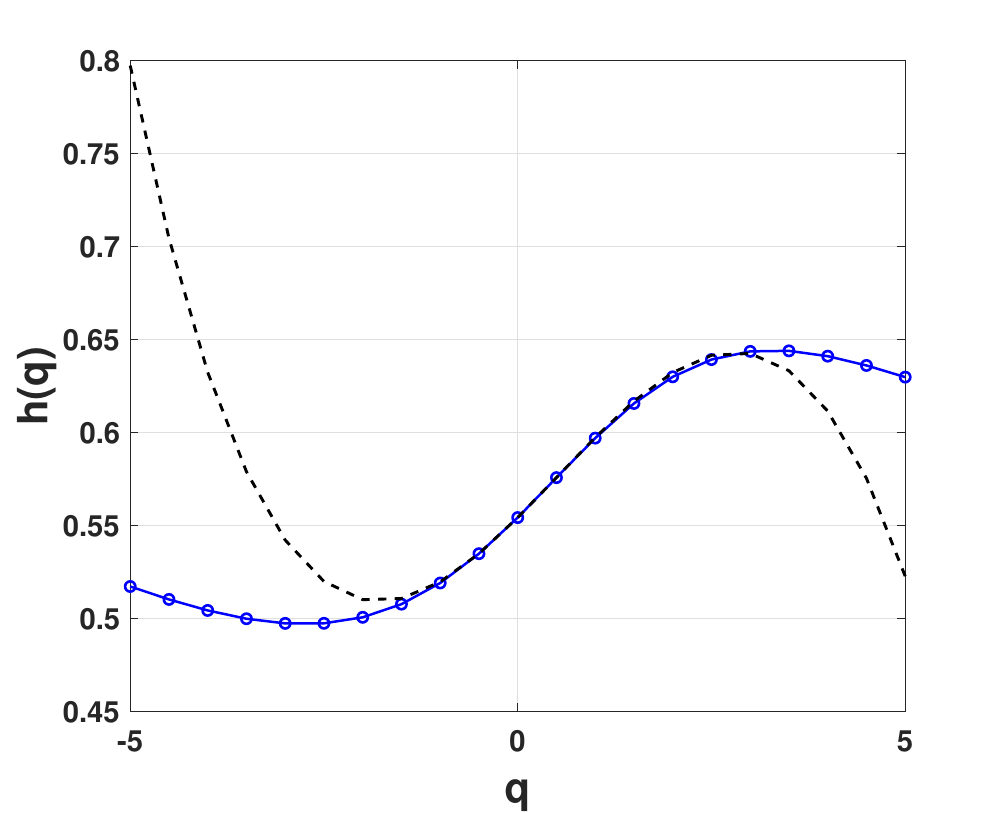}
            \put(-3,75){\textbf{(b)}}
        \end{overpic}

        \vspace{0.5cm}

        \begin{overpic}[width=\linewidth,height=0.25\textheight,
                        keepaspectratio]
            {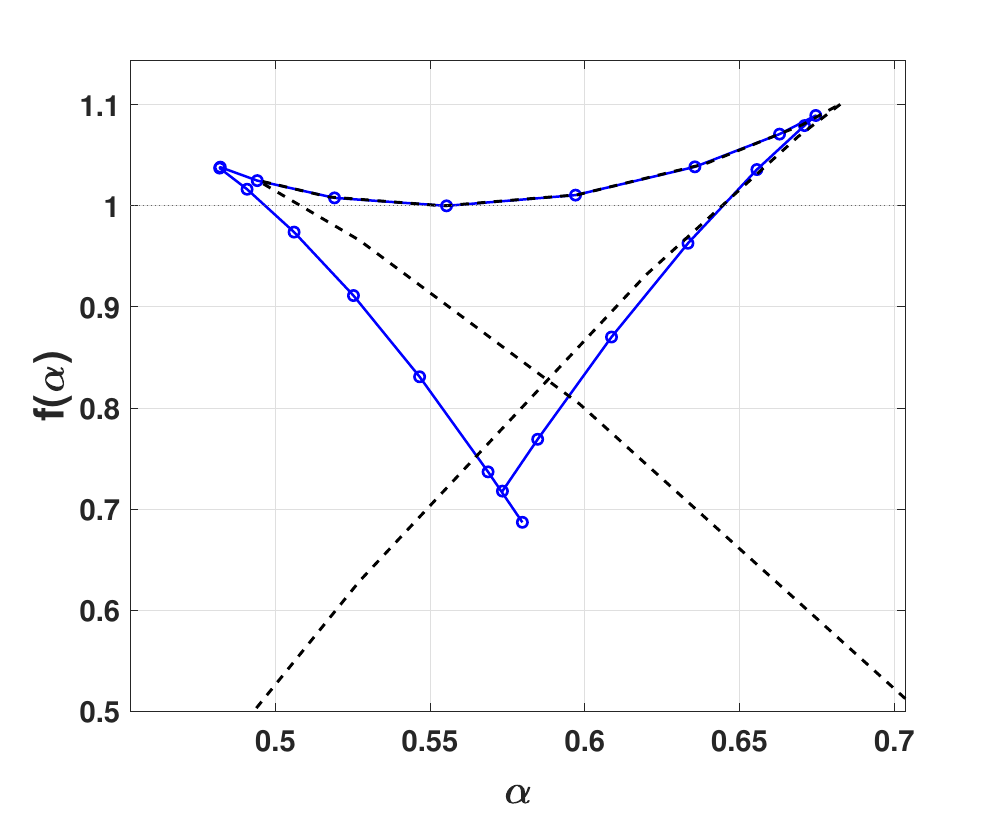}
            \put(-3,75){\textbf{(c)}}
        \end{overpic}
    \end{minipage}

  \caption{Multifractal analysis of the heterogeneous time series of Fig.~\ref{fig:sandwich_P}, of length \(N=2^{24}\) with \(H_0=0.3\), \(H_c=0.7\), \(\lambda_0^2=\lambda_c^2=0.05\) and \(p_c=0.5\). (a) The first four cumulants \(\kappa_n(s)\), \(n=1,\ldots,4\), of the logarithmic local fluctuations \(X=\ln R\) as functions of \(\ln s\). (b) Generalized Hurst exponent \(h(q)\) obtained directly from MFDFA and from the cubic polynomial using the fitted cumulant slopes \(\hat{c}_n\) in Eq.~\eqref{eq:h_cumulants_c}. (c) Corresponding multifractal spectra \(f(\alpha)\). Solid curves represent numerical estimates, while dashed lines represent linear fits in (a) and cumulant approximations in (b) and (c).}
\label{fig:cumulant_multibranch}
\end{figure*}

Fig.~\ref{fig:cumulant_multibranch} shows the multifractal analysis of the heterogeneous time series. In Fig.~\ref{fig:cumulant_multibranch}(a), the first and third cumulants of \(X=\ln R\) vary approximately linearly with \(\ln s\), while the second increases and the fourth decreases with a slight curvature. For simplicity, we fit all four cumulants with straight lines over the range of scales considered and use their slopes as effective coefficients \(\hat{c}_n\). Using these coefficients in Eq.~\eqref{eq:h_cumulants_c} and retaining terms up to the fourth cumulant gives a cubic polynomial for \(h(q)\) that is independent of \(s\), for which \(d\alpha/dq\simeq \hat{c}_2+\hat{c}_3q+\hat{c}_4q^2/2\). Since \(\hat{c}_2>0\), \(\alpha(q)\) increases near \(q=0\), while \(\hat{c}_4<0\) causes it to turn back at larger \(|q|\) in the truncated approximation. The cumulant representation thus relates the folding of the spectrum to the widening of the local fluctuation distribution with scale and to the change in its shape. The polynomial approximation, shown as the dashed line in Fig.~\ref{fig:cumulant_multibranch}(b), reproduces the nonmonotonic behavior of the direct estimate of \(h(q)\) (solid line) near the turning region but deviates at larger \(|q|\), where the truncated expansion becomes less accurate. The corresponding spectra in Fig.~\ref{fig:cumulant_multibranch}(c) are both multibranched, although the outer parts of the polynomial spectrum are artifacts of the truncation. Unlike in the binomial cascade, however, the turning points are also present in the spectrum obtained directly from \(h(q)\), indicating that the multibranching is not caused by truncating the cumulant expansion.

\section{Multibranching in financial time series}
\label{sec:finance}
\begin{figure}[h]
    \centering
    \includegraphics[width=\linewidth]{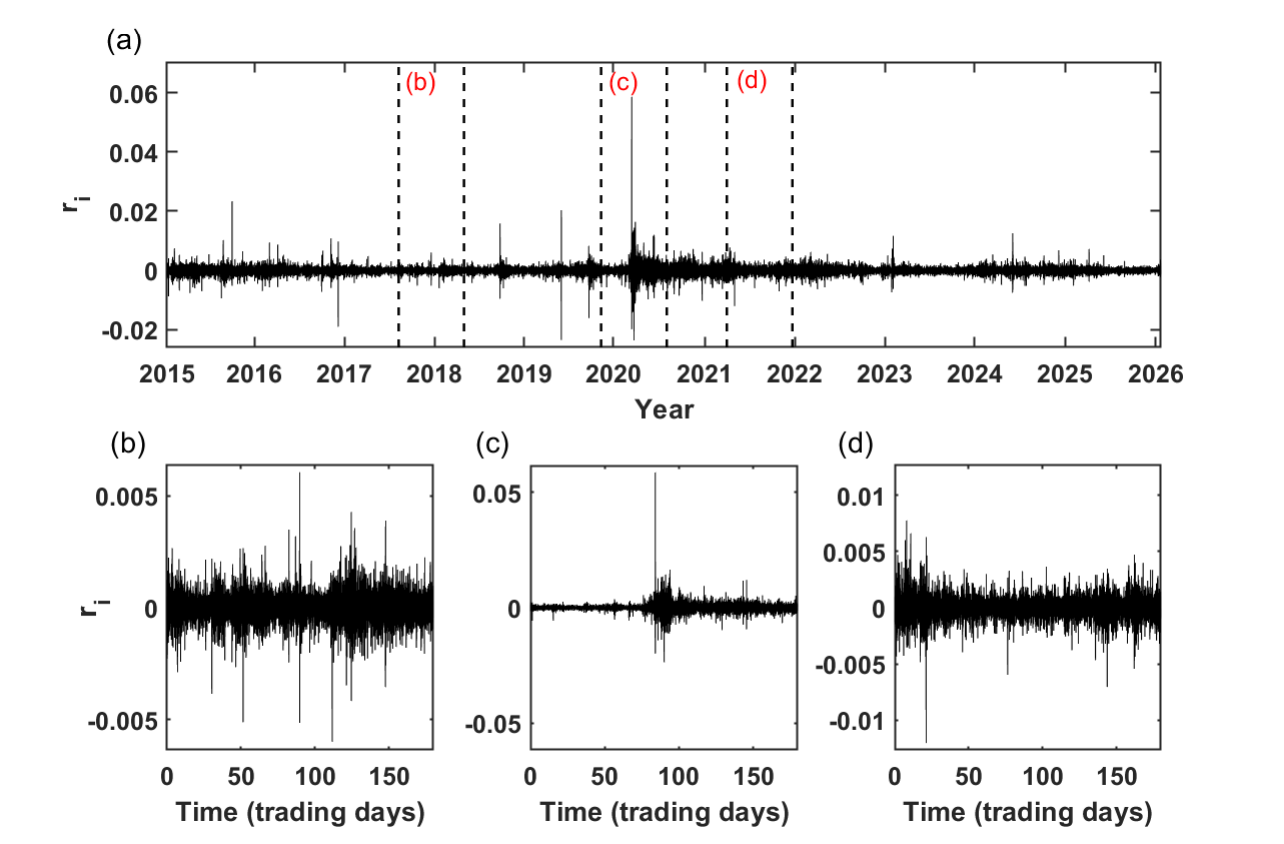}
    \caption{One-minute log returns of the Nifty Bank index showing (a) the entire time series from January 2015 to April 2026. The dashed lines mark three windows of 180 trading days, shown enlarged in (b) August 8, 2017 to April 30, 2018, (c) November 14, 2019 to August 3, 2020, and (d) April 1, 2021 to December 22, 2021.}
    \label{Fig:ts_nifty}
\end{figure}

As an example of a time series that contains both isolated extreme events and extended periods of enhanced volatility, we consider the Nifty Bank index, an index of the banking sector of the National Stock Exchange of India. We use its one-minute closing values from January \(9\), \(2015\) to April \(22\), \(2026\), obtained from a publicly available repository~\cite{Kapri2026}, and the data and analysis code used here are archived in Ref.~\cite{Zenodo2026}. Fig.~\ref{Fig:ts_nifty}(a) shows the log returns \(r_i=\ln P_i-\ln P_{i-1}\), where \(P_i\) is the closing value of the index in the \(i\)th trading minute, from January 9, 2015 to April 22, 2026. Returns spanning gaps longer than five minutes, which include the overnight and weekend price changes, are excluded. Zero returns, which account for less than \(0.4\%\) of the returns in each window, are also excluded. In particular, the trading halts of March \(13\) and \(23\), \(2020\), are recorded in the data as long runs of unchanged index values, which would otherwise produce windows with vanishing local fluctuations. The remaining returns are joined together without interpolation. Fig.~\ref{Fig:ts_nifty}(b)--(d) show enlarged views of three windows of 180 trading days each, marked by the dashed lines in Fig.~\ref{Fig:ts_nifty}(a). The first window, from August 8, 2017 to April 30, 2018, contains a single day, December 18, 2017, on which eleven returns exceeded five times the standard deviation of the window within the first twenty minutes of trading. The second, from November 14, 2019 to August 3, 2020, contains the COVID-19 crash. In the second window, volatility remained elevated for several weeks. The standard deviation of the returns was about five times its February \(2020\) value in March and remained more than twice as large through June, before calmer periods returned.  

\begin{figure*}[!h]
    \centering

    \begin{minipage}[c]{0.62\textwidth}
        \centering
        \begin{overpic}[width=\linewidth]
            {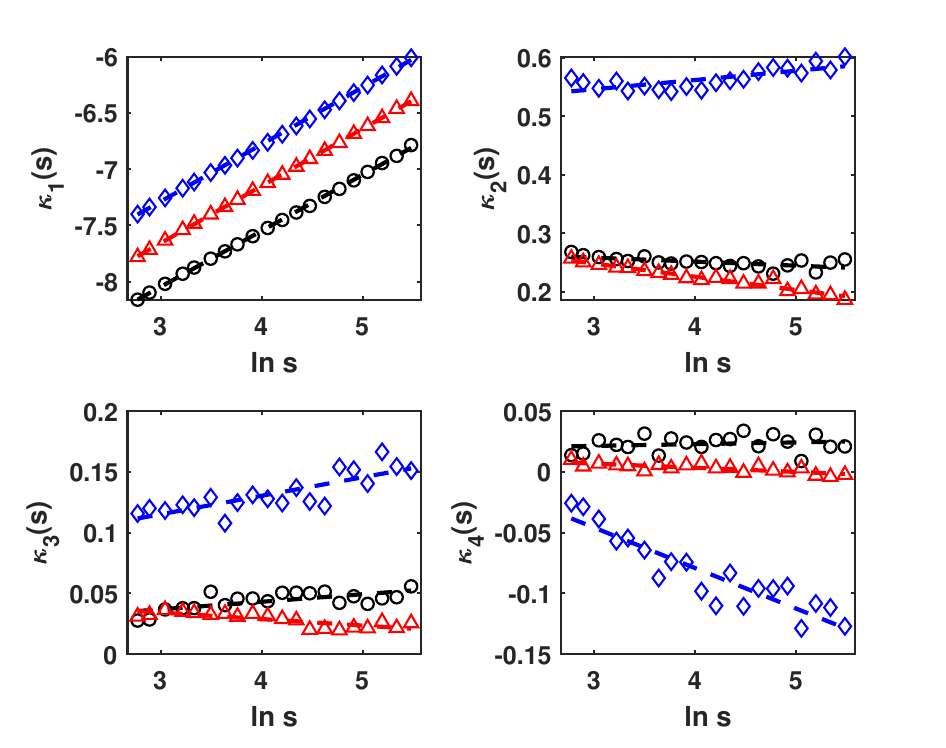}
            \put(2,70){\textbf{(a)}}
        \end{overpic}
    \end{minipage}
    \hfill
    \begin{minipage}[c]{0.34\textwidth}
        \centering

        \begin{overpic}[width=\linewidth,height=0.25\textheight,
                        keepaspectratio]
            {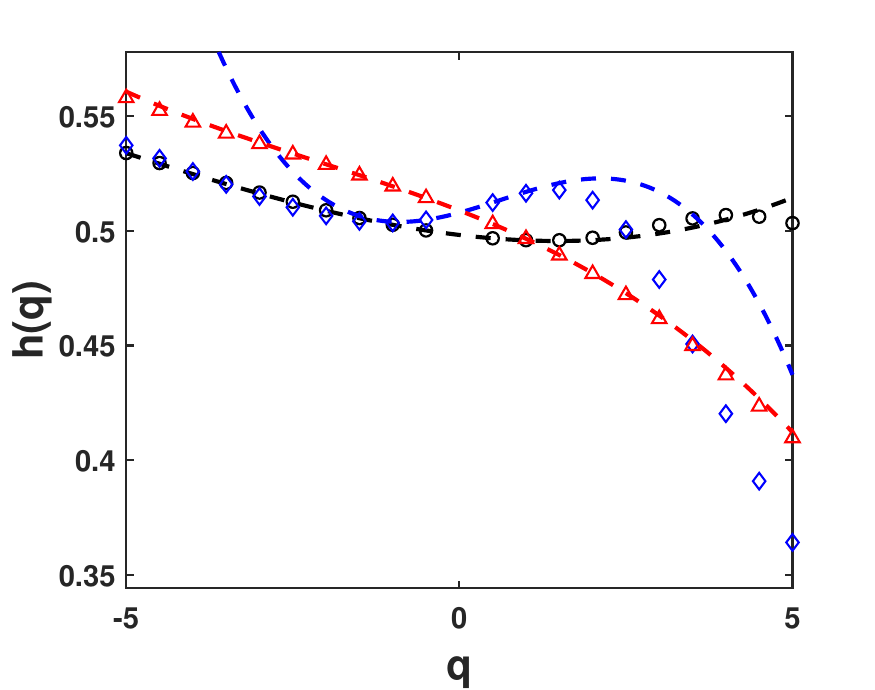}
            \put(-3,75){\textbf{(b)}}
        \end{overpic}

        \vspace{0.5cm}

        \begin{overpic}[width=\linewidth,height=0.25\textheight,
                        keepaspectratio]
            {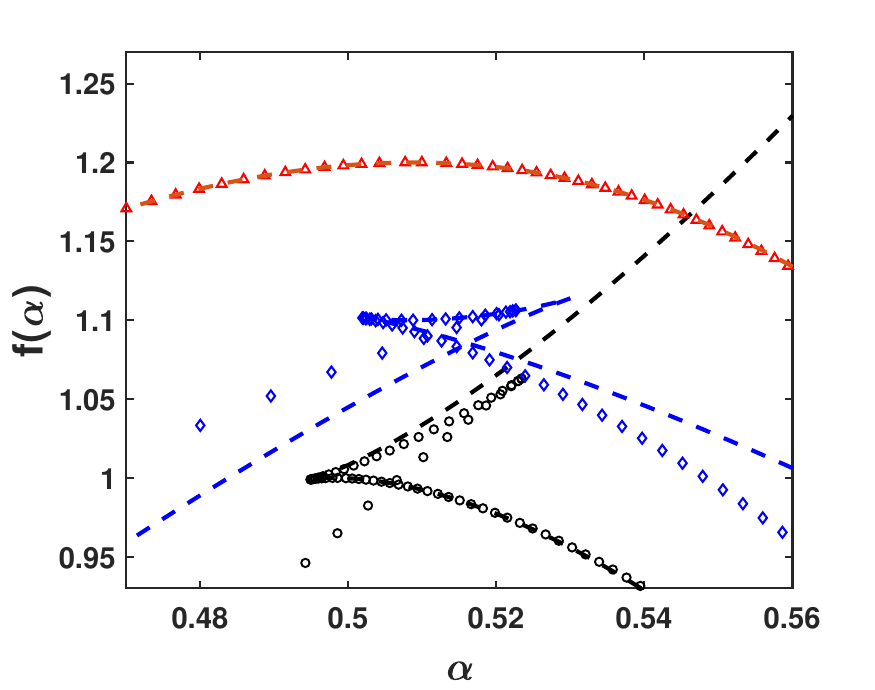}
            \put(-3,75){\textbf{(c)}}
        \end{overpic}
    \end{minipage}

    \caption{Cumulant analysis of the three windows of the Nifty Bank time series in Fig.~\ref{Fig:ts_nifty} for \(2017\) (circles), \(2020\) (diamonds) and \(2021\) (triangles), showing (a) the first four cumulants \(\kappa_n(s)\) of \(\ln R\) as functions of \(\ln s\), with linear fits (dashed lines), (b) the generalized Hurst exponent \(h(q)\) obtained from MFDFA, together with the four-cumulant approximation obtained from the slopes of these fits (dashed lines), and (c) the corresponding multifractal spectra, enlarged around their maxima. For clarity, the spectra for \(2020\) and \(2021\) are shifted up by \(0.1\) and \(0.2\), respectively.}
\label{fig:nifty_cumulants}
\end{figure*}
Fig.~\ref{fig:nifty_cumulants}(a) shows the first four cumulants of \(\ln R\) for the three windows. The first cumulants increase with nearly the same slope, \(\hat{c}_1=0.498\), \(0.508\) and \(0.509\) for \(2017\), \(2020\) and \(2021\), respectively, but are shifted relative to each other. The shift reflects the different volatility of the windows, since \(\kappa_1(s)\) is the mean of \(\ln R\) at scale \(s\), and a higher mean corresponds to larger local fluctuations. For \(2020\), the second and third cumulants increase with \(\ln s\), while the fourth decreases, with slopes \(\hat{c}_2=0.016\), \(\hat{c}_3=0.015\) and \(\hat{c}_4=-0.033\). For \(2021\), all three slopes, \(\hat{c}_2=-0.023\), \(\hat{c}_3=-0.005\) and \(\hat{c}_4=-0.003\), are negative. For \(2017\), the slopes are \(\hat{c}_2=-0.007\), \(\hat{c}_3=0.006\), and \(\hat{c}_4=0.001\). The corresponding \(h(q)\) in Fig.~\ref{fig:nifty_cumulants}(b) decreases monotonically for \(2021\), but increases over a range of positive \(q\) for both \(2020\) and \(2017\). As a result, the spectra of both \(2017\) and \(2020\) in Fig.~\ref{fig:nifty_cumulants}(c) fold near their maxima, while that of \(2021\) is single-branched. Since \(h(q)\) increases over these ranges of \(q\), \(f(\alpha)\) exceeds \(1\) there, as discussed in Sec.~\ref{sec:multibranch}. The four-cumulant approximation, from \(d\alpha/dq\simeq \hat{c}_2+\hat{c}_3q+\hat{c}_4q^2/2\), gives turning points of \(\alpha(q)\) at \(q=-0.62\) and \(1.53\) for \(2020\), close to those of the MFDFA estimate at \(q\approx-0.75\) and \(1\). For \(2017\), it reproduces the turning point at \(q\approx1\), while its second turning point lies at \(q\approx-13\), far outside the range of \(q\) considered. The second turning point of the MFDFA estimate, at \(q\approx3.3\), is not captured by the four-cumulant approximation.

Although both the \(2017\) and \(2020\) windows show multibranch spectra, their sensitivity to extreme events differs. The multibranching in \(2020\) is more robust than in \(2017\). Removing the day with the largest returns, December \(18\), \(2017\), and joining the remaining returns makes the \(2017\) spectrum single-branched, whereas in \(2020\) the turning points remain even when the three days with the largest returns are removed. The multibranching in \(2017\) is consistent with an isolated event, while that in $2020$ is consistent with an extended period of enhanced volatility. In \(2020\), the local fluctuations during the crash are much larger than in the calmer periods, giving a large difference \(\Delta\kappa_1(s)\) between their first cumulants. For two monofractal regions, \(c_2(s)\) is proportional to \(\Delta H\,\Delta\kappa_1(s)\) (see Eq.~\eqref{eq:app_cn} in Appendix~\ref{app:two_region1}). Thus, even a small difference in Hurst exponents can contribute to the scale dependence of the second cumulant when \(\Delta\kappa_1(s)\) is large.  For \(2017\), the event lasts a single day, which is too short for its Hurst exponent to be estimated reliably. The signs of the slopes in \(2020\), \(\hat{c}_2>0\) and \(\hat{c}_4<0\), agree with those found for the heterogeneous time series in Sec.~\ref{sec:heterogeneous}.

\section{Conclusions}
\label{sec:conclusions}

In this paper, we have examined how multibranch spectra arise in MFDFA by expressing the generalized Hurst exponent in terms of the scale dependence of the cumulants of the logarithm of the local fluctuations. The cumulant expansion is particularly useful near \(q=0\), where the first few cumulants can account for the turning points of the spectrum. For time series such as the binomial cascade and the homogeneous self-affine time series, the cumulants vary linearly with \(\ln s\), and the spectra are single-branched. However, for a heterogeneous time series containing regions with different Hurst exponents, the mixing of these regions changes how the cumulants depend on scale, which can cause the spectrum to become multibranched. Multibranch spectra are also observed 
in one-minute returns of the Nifty Bank index, with the multibranching being more robust in the window containing an extended period of enhanced volatility than in the window containing an isolated extreme event.

\begin{acknowledgments}
We thank Namrata Joshi, Yiu-Man Wong, and Brad Antanaitis for many helpful discussions, their careful reading of the manuscript, and their valuable comments.
\end{acknowledgments}

\section*{Data Availability}
The Nifty Bank data and the analysis code used in this study are publicly available~\cite{Kapri2026,Zenodo2026}.

\appendix

\section{Cumulants of the binomial cascade}
\label{app:bc_cumulants}
In the time series constructed from the binomial cascade, each window of size \(s=2^r\) lies below a node at level \(L-r=L-\ln s/\ln2\). Substituting the distribution in Eq.~\eqref{eq:bc_PR} into Eq.~\eqref{eq:Mqs} and summing the binomial series, \(M(q,s)\) becomes
\begin{equation}
M(q,s)=\frac{\Phi(s)^q}{2^{L-r}}\sum_{k=0}^{L-r}\binom{L-r}{k}\left(m_0^k m_1^{L-r-k}\right)^q
=\Phi(s)^q\left(\frac{m_0^q+m_1^q}{2}\right)^{L-\ln s/\ln2}.
\end{equation}
Taking the logarithm gives
\begin{equation}
\ln M(q,s)=q\ln\Phi(s)+\left(L-\frac{\ln s}{\ln2}\right)\ln\!\left(\frac{m_0^q+m_1^q}{2}\right).
\label{eq:app_bc_cgf}
\end{equation}
Note that, since \(F_q(s)=M(q,s)^{1/q}\), differentiating \(\ln F_q(s)=q^{-1}\ln M(q,s)\) with respect to \(\ln s\) directly gives \(h(q,s)= d\ln\Phi(s)/d\ln s - q^{-1}\log_2\left[(m_0^q+m_1^q)/2\right]\). When \(\Phi(s)\) is approximately constant, the first term can be neglected, recovering \(h(q) = \left[1-\log_2(m_0^q+m_1^q)\right]/q\), which is Eq.~\eqref{eq:bc_h} obtained from the partition function.
With \(\eta=\ln(m_0/m_1)\), we can write \(m_0^q+m_1^q=(m_0m_1)^{q/2}\left(e^{q\eta/2}+e^{-q\eta/2}\right)=2(m_0m_1)^{q/2}\cosh(q\eta/2)\), and therefore
\begin{equation}
\ln\!\left(\frac{m_0^q+m_1^q}{2}\right)=\frac{q}{2}\ln(m_0m_1)+\ln\cosh\!\left(\frac{q\eta}{2}\right).
\end{equation}
Representing the expansion of \(\ln\cosh y\) in terms of the Bernoulli numbers, we have
\begin{equation}
\ln\cosh y=\sum_{n=1}^{\infty}\frac{2^{2n}(2^{2n}-1)B_{2n}}{2n\,(2n)!}\,y^{2n}.
\end{equation}
For \(y=q\eta/2\), the factor \(2^{2n}\) cancels, giving
\begin{equation}
\ln\cosh\!\left(\frac{q\eta}{2}\right)=\sum_{n=1}^{\infty}\frac{(2^{2n}-1)B_{2n}}{2n\,(2n)!}\,\eta^{2n}q^{2n}.
\end{equation}
Comparing powers of \(q\) in Eq.~\eqref{eq:app_bc_cgf} with Eq.~\eqref{Eq:M_qs_cumulant_form} gives the cumulants
\begin{align}
\kappa_1(s)&=\ln\Phi(s)+\frac12\left(L-\frac{\ln s}{\ln2}\right)\ln(m_0m_1), \nonumber\\
\kappa_{2n}(s)&=\left(L-\frac{\ln s}{\ln2}\right)\frac{(2^{2n}-1)B_{2n}}{2n}\,\eta^{2n}, \nonumber\\
\kappa_{2n+1}(s)&=0,
\end{align}
for \(n\ge1\), for example \(\kappa_2(s)=(L-\ln s/\ln2)\,\eta^2/4\) and \(\kappa_4(s)=-(L-\ln s/\ln2)\,\eta^4/8\). The odd cumulants beyond the first vanish because \(\ln\cosh\) is even. Dividing \(\ln M(q,s)\) by \(q\) gives Eq.~\eqref{eq:bc_lnFq}, and differentiating with respect to \(\ln s\), neglecting the scale dependence of \(\Phi(s)\), gives Eq.~\eqref{eq:bc_hq_series}. The generalized Hurst exponent is therefore
\begin{equation}
h(q)=-\frac{1}{q\ln2}\left[\frac{q}{2}\ln(m_0m_1)+\ln\cosh\!\left(\frac{q\eta}{2}\right)\right]
=-\frac{1}{q}\log_2\!\left(\frac{m_0^q+m_1^q}{2}\right)
=\frac{1-\log_2(m_0^q+m_1^q)}{q},
\end{equation}
which is Eq.~\eqref{eq:bc_h}.

\section{Cumulants of the heterogeneous time series}
\label{app:two_region1}
For a heterogeneous time series of length \(N\), with Hurst exponent \(H_c\) in the central region and \(H_0\) in the two outer regions, the distribution of \(X=\ln R\) at scale \(s\) can be written as
\begin{equation}
\rho_s(X)=p_c\,\rho_s^{c}(X)+p_0\,\rho_s^{0}(X).
\label{eq:app_mixture_P}
\end{equation}
Here, \(p_c\) and \(p_0=1-p_c\) are the fractions of the series occupied by the central and outer regions, respectively. We assume \(s\) is much smaller than the length of each region, so that the contributions from windows crossing the interfaces can be neglected. Using \(p_0=1-p_c\), the moment-generating function \(M(q,s)=\int e^{qX}\rho_s(X)\,dX\) becomes
\begin{equation}
M(q,s)=M_0(q,s)+p_c\left[M_c(q,s)-M_0(q,s)\right]
=M_0(q,s)\left[1+p_c\left(\frac{M_c(q,s)}{M_0(q,s)}-1\right)\right],
\label{eq:app_M_split}
\end{equation}
where \(M_c\) and \(M_0\) are the moment-generating functions of \(X\) in the homogeneous central and outer regions, respectively. For each region, as in Eq.~\eqref{eq:hom_lnM}, we can write \(\ln M_c(q,s)=q\kappa_1^{(c)}(s)+\sum_{n\geq2}\kappa_n^{(c)}(s)q^n/n!\) and \(\ln M_0(q,s)=q\kappa_1^{(0)}(s)+\sum_{n\geq2}\kappa_n^{(0)}(s)q^n/n!\), where only the first cumulant depends on \(s\), while the higher-order cumulants are independent of scale. We write \(M_c(q,s)/M_0(q,s)=e^{\Lambda(q,s)}\), where \(\Lambda(q,s)=q\,\Delta\kappa_1(s)+\sum_{n\geq2}\Delta\kappa_n q^n/n!\), with \(\Delta\kappa_1(s)=\kappa_1^{(c)}(s)-\kappa_1^{(0)}(s)\) and \(\Delta\kappa_n=\kappa_n^{(c)}-\kappa_n^{(0)}\) for \(n\geq2\), which are independent of scale. Since \(\partial\kappa_1^{(c)}(s)/\partial\ln s=H_c\) and \(\partial\kappa_1^{(0)}(s)/\partial\ln s=H_0\), we have \(\partial\Lambda/\partial\ln s=q(H_c-H_0)=q\,\Delta H\). Using \(h(q,s)=q^{-1}\,\partial\ln M(q,s)/\partial\ln s\), we obtain Eq.~\eqref{eq:hetero_h} for the local scaling exponent.

The cumulant slopes \(c_n(s)\) can also be obtained by expanding Eq.~\eqref{eq:hetero_h} in powers of \(q\). For the first four slopes, only terms up to \(q^3\) are required, and comparing with Eq.~\eqref{eq:h_cumulants_c} gives
\begin{align}
c_1(s)&=p_cH_c+p_0H_0,\nonumber\\
c_2(s)&=2p_cp_0\,\Delta H\,\Delta\kappa_1(s),\nonumber\\
c_3(s)&=3p_cp_0\,\Delta H\left[\Delta\kappa_2+(1-2p_c)\Delta\kappa_1(s)^2\right],\nonumber\\
c_4(s)&=4p_cp_0\,\Delta H\left[\Delta\kappa_3+3(1-2p_c)\Delta\kappa_1(s)\Delta\kappa_2+(1-6p_cp_0)\Delta\kappa_1(s)^3\right].
\label{eq:app_cn}
\end{align}
In the expressions above, only \(\Delta\kappa_1(s)\) depends on the scale, with \(\partial\Delta\kappa_1(s)/\partial\ln s=\Delta H\). For \(p_c=p_0=1/2\), as in Fig.~\ref{fig:cumulant_multibranch}, they reduce to \(c_1(s)=(H_c+H_0)/2\), \(c_2(s)=\Delta H\,\Delta\kappa_1(s)/2\), \(c_3(s)=3\Delta H\,\Delta\kappa_2/4\) and \(c_4(s)=\Delta H\left[\Delta\kappa_3-\Delta\kappa_1(s)^3/2\right]\). The slopes \(c_1(s)\) and \(c_3(s)\) are constants, so \(\kappa_1(s)\) and \(\kappa_3(s)\) vary linearly with \(\ln s\). For \(\kappa_3(s)\), this is a consequence of \(p_c=1/2\), for which the term \((1-2p_c)\Delta\kappa_1(s)^2\) in \(c_3(s)\) vanishes. The slopes \(c_2(s)\) and \(c_4(s)\) depend on powers of \(\Delta\kappa_1(s)\), so \(\kappa_2(s)\) and \(\kappa_4(s)\) vary nonlinearly with \(\ln s\), which gives rise to the curvature observed in Fig.~\ref{fig:cumulant_multibranch}(a).

\bibliographystyle{apsrev4-2}
\bibliography{multifractal} 

\end{document}